\documentclass[preprint,12pt,authoryear]{elsarticle}

\usepackage{graphicx}
\usepackage{float}
\usepackage{subcaption}
\usepackage{adjustbox}
\usepackage{multirow}
\usepackage{amsmath,amssymb,amsfonts}
\usepackage{amsthm}
\usepackage{booktabs}
\usepackage{array}
\usepackage{tabularx}
\usepackage{longtable}
\usepackage{rotating}
\usepackage{xcolor}
\usepackage[hyphens]{url}
\usepackage[hidelinks]{hyperref}

\makeatletter
\def\ps@pprintTitle{%
  \let\@oddhead\@empty\let\@evenhead\@empty
  \let\@oddfoot\@empty\let\@evenfoot\@empty}
\makeatother

\usepackage{lineno}

\begin{document}

\begin{frontmatter}

\title{Spatial Simplex Regression for Bounded Areal Outcomes}

\author[futa,aima,cms]{Olamide Akeboi\corref{cor1}}
\ead{olamide.akeboi@coronams.com}
\author[niehs]{Osafu Augustine Egbon}
\author[futa]{Ezra Gayawan}
\cortext[cor1]{Corresponding author.}

\affiliation[futa]{organization={Department of Statistics, Federal University
  of Technology}, city={Akure}, state={Ondo State}, country={Nigeria}}
\affiliation[aima]{organization={African Institute of Modelling and
  Analytics}, city={Abuja}, state={FCT}, country={Nigeria}}
\affiliation[cms]{organization={Corona Management Systems},
  country={Nigeria}}
\affiliation[niehs]{organization={National Institute of Environmental Health
  Sciences, National Institutes of Health}, city={Research Triangle Park},
  state={North Carolina}, country={USA}}

\begin{abstract}
Bounded continuous outcomes, such as coverage and mortality proportions, are
routinely modelled with beta regression. The simplex distribution is the main
parametric alternative: it places more density near the boundaries at a given
mean, and its dispersion parameter directly scales a unit deviance. When such
outcomes are observed on areal units they are spatially dependent, yet spatial
formulations of simplex regression have received little attention. We
introduce spatial simplex regression, which adds a scaled
Besag--York--Molli\'e (BYM2) random effect, separating structured from
unstructured residual variation, to a Bayesian simplex model estimated by
Hamiltonian Monte Carlo. We benchmark it against spatial beta regression and a
non-spatial simplex model across three data-generating processes, two
spatial-signal levels, three sample sizes and 100 replicates per cell. Under
correct specification, the spatial simplex achieves near-nominal fixed-effect
coverage and high latent-field recovery, with approximately
inverse-square-root empirical scaling; fitted to simplex-generated outcomes
near the boundaries, the spatial beta undercovers and loses efficiency.
Calibration deteriorates under mild beta misspecification and fails
substantially under severe misspecification, where the spatial beta performs
better. Covariate-dependent simplex dispersion is recovered well, but 5\%
gross-error contamination, especially near the boundaries, causes marked
losses. In an application to under-5 mortality across 54 African countries,
the spatial models have similar predictive accuracy; a variance-function
diagnostic favours the beta, and the BYM2 mixing parameter is weakly
identified. Spatial simplex regression is therefore a specialised alternative
to, rather than a default replacement for, spatial beta regression.
\end{abstract}


\end{frontmatter}

\section{Introduction}
\label{sec:introduction}

Continuous proportions confined to the open unit interval $(0,1)$ arise
routinely in the health and social sciences: immunisation coverage, land-use
fractions, mortality fractions, literacy rates. Boundedness is a structural
feature of the data-generating process, and the Gaussian linear model respects
neither it nor the variance shrinkage that accompanies it near the boundaries
\citep{ferrari2004, kieschnick2003}. When \citet{kieschnick2003} compared
candidate regression specifications on two empirical samples of economic and
political proportions, the beta and the simplex were the only fully parametric
choices the data could not reject.

Beta regression \citep{ferrari2004} has since become the default, with
extensions for bias correction, nonlinear predictors and variable precision
\citep{simas2010}. The simplex distribution \citep{barndorff1991} is the
principal alternative: its density places greater relative mass near the
boundaries at the same mean, and it has been extended to longitudinal data
\citep{song2000, qiu2008}, heteroskedastic dispersion \citep{song2004} and
nonlinear predictors \citep{espinheira2018}. Neither family universally
dominates the other; the choice depends on features of the data at hand
\citep{espinheira2019}.

Neither addresses spatial dependence. Where outcomes are observed on areal
units, ignoring spatial structure inflates the effective sample size and yields
anticonservative intervals. The conditional autoregressive framework
\citep{besag1974}, extended to the Besag--York--Molli\'e model
\citep{besag1991} and reparameterised as BYM2 \citep{riebler2016}, is the
established remedy, and has been embedded in beta regression
\citep{kalhori2018, paradinas2016}. Studies embedding structured areal
dependence within a simplex framework, by contrast, have received little
attention.

This gap matters because a spatial beta model is not a substitute for a
spatial simplex model when the simplex is the appropriate family. The two
families have different variance functions, $\mu(1-\mu)$ for the beta and
$\mu^3(1-\mu)^3$ for the simplex, so they imply different mean--variance
relationships and, near the boundaries, different tail behaviour; the reasons
for preferring the simplex for a given dataset (boundary concentration and an
interpretable dispersion sub-model) are exactly the features a beta model
cannot reproduce. Nor is a non-spatial simplex model adequate for areal data.
Residual spatial dependence that is left out of the mean sub-model does not
disappear: it is absorbed into the dispersion parameter, which inflates
$\sigma^2$, distorts the dispersion sub-model that motivates the simplex in
the first place, and treats correlated observations as independent, so that
intervals for covariate effects are too narrow \citep{banerjee2014}. A simplex model with an explicit areal random
effect is therefore needed if the advantages of the simplex family are to
carry over to spatially indexed proportions.

This paper introduces the spatial simplex regression model, estimated by
Hamiltonian Monte Carlo in Stan \citep{carpenter2017}, and characterises its
operating conditions against spatial beta regression and a non-spatial simplex
GLM across three data-generating processes (DGPs), two spatial configurations
and three sample sizes at 100 replicates per cell. We assess finite-design
calibration and empirical sample-size scaling, predictive performance, and
spatial recovery under correct specification, then quantify deterioration
under beta-generated outcomes, boundary concentration, heteroskedasticity,
and contamination. We treat the observed scaling as empirical evidence rather
than an asymptotic theorem and the BYM2 mixing parameter cautiously because it
is weakly identified in the simulated range.

The rest of the article is structured as follows. Section~\ref{sec:methodology}
specifies the model and its estimation. Section~\ref{sec:simdesign} describes
the simulation design following the ADEMP framework (Aims, Data-generating
mechanisms, Estimands, Methods, Performance measures) of \citet{morris2019}.
Section~\ref{sec:results} reports simulation results,
Section~\ref{sec:application} the application to under-5 mortality across 54
African countries, and Section~\ref{sec:discussion} the synthesis, limitations
and future work. Supplementary material is referenced with the prefix ``S''.

\section{The Spatial Simplex Regression Model}
\label{sec:methodology}

\subsection{Specification}
\label{subsec:model}

Let $Y_i \in (0,1)$ be an outcome for observation $i = 1,\ldots,N$ located in
areal unit $k \in \{1,\ldots,Q\}$. Conditional on the spatial random effects,
$Y_i \mid \mu_i, \sigma_i^2 \overset{\mathrm{ind}}{\sim}
\mathrm{Simplex}(\mu_i, \sigma_i^2)$ with density
\begin{equation}
\begin{aligned}
f(y_i;\mu_i,\sigma_i^2)
  &= \left[2\pi\sigma_i^2 y_i^3(1-y_i)^3\right]^{-1/2}
     \exp\!\left\{-\frac{d(y_i;\mu_i)}{2\sigma_i^2}\right\}, \\
d(y;\mu)
  &= \frac{(y-\mu)^2}{y(1-y)\,\mu^2(1-\mu)^2}.
\end{aligned}
\label{eq:simplex}
\end{equation}
for $0<y_i<1$. The simplex distribution belongs to the dispersion model family
\citep{barndorff1991} with $\mathrm{E}[Y_i\mid\mu_i]=\mu_i$ and variance
function $V(\mu_i)=\mu_i^3(1-\mu_i)^3$. Two features of \eqref{eq:simplex}
recur below. The factor $[y^3(1-y)^3]^{-1/2}$ concentrates density near the
boundaries relative to the beta at the same mean. And $d(y;\mu)$ is unbounded
as $y \to 0$ or $y \to 1$, so a single near-boundary observation can dominate
the log-likelihood; this drives the heavy-tailed sampling behaviour of
Section~\ref{subsec:consistency} and the contamination sensitivity of
Section~\ref{subsec:sensitivity}.

The mean and dispersion are linked to covariates as
\begin{equation}
\operatorname{logit}(\mu_i) = \mathbf{x}_i^\top\boldsymbol{\beta} + \phi_{k[i]},
\qquad
\log(\sigma^2_i) = \mathbf{z}_i^\top\boldsymbol{\gamma},
\label{eq:submodels}
\end{equation}
with $\boldsymbol{\beta}\in\mathbb{R}^p$, $\boldsymbol{\gamma}\in\mathbb{R}^q$,
and $\phi_{k[i]}$ is the spatial effect of the unit containing observation $i$.
Where $\mathbf{x}_i$ and $\mathbf{z}_i$ share covariates, location and
dispersion effects are only weakly separated; we rely on the tighter prior on
$\boldsymbol{\gamma}$ given in Section~\ref{subsec:priors}
(Table~\ref{tab:priors}) and return to the practical implication in
Section~\ref{sec:discussion}. The logit link keeps fitted means in $(0,1)$,
and the log link ensures that $\sigma^2_i$ is positive; the homoskedastic case
sets $\mathbf{z}_i=1$. The dispersion sub-model \citep{song2004} is the
structural feature that distinguishes this formulation from spatial beta
regression with a variable-precision sub-model \citep{simas2010}: because
$\sigma^2_i$ scales the unit deviance $d(y_i;\mu_i)$ directly, the
coefficients $\boldsymbol{\gamma}$ have a dispersion-model interpretation that
does not depend on $\mu_i$, whereas the effect of a beta precision coefficient
on the variance changes with the mean. We evaluate this sub-model in
Section~\ref{subsec:sensitivity}.

The spatial effects follow the BYM2 specification of \citet{riebler2016},
\begin{equation}
\phi_k = \sigma_\phi
  \left(\sqrt{1-\rho}\,v_k + \sqrt{\rho}\,u_k^*\right), \quad k=1,\ldots,Q,
\label{eq:bym2}
\end{equation}
where $\sigma_\phi>0$ is the marginal standard deviation of the spatial
effect, $\rho\in[0,1]$ is the proportion of that variance which is spatially
structured, $v_k \overset{\mathrm{iid}}{\sim} N(0,1)$ captures unstructured
heterogeneity, and $u_k^*$ is a spatially structured intrinsic conditional
autoregressive (ICAR) component scaled to unit marginal variance
\citep{sorbye2014}. The ICAR component is a Gaussian Markov random field
\citep{besag1974, rue2005} with density
\begin{equation}
p(\mathbf{u}^*) \propto
  \exp\!\left(-\tfrac{1}{2}\,\mathbf{u}^{*\top}\mathbf{Q}^*\mathbf{u}^*\right),
\qquad \textstyle\sum_{k=1}^{Q} u_k^* = 0,
\label{eq:icar}
\end{equation}
and precision $\mathbf{Q}^*=s(\mathbf{D}-\mathbf{W})$, where $\mathbf{W}$ is
the binary adjacency matrix ($w_{kl}=1$ if units $k$ and $l$ share a border
and $0$ otherwise), $\mathbf{D}=\mathrm{diag}(w_{1+},\ldots,w_{Q+})$ with
$w_{k+}=\sum_{l} w_{kl}$ the number of neighbours of unit $k$, and $s$ is the
scaling factor that gives $\mathbf{u}^*$ unit generalised variance. Since
$\mathbf{D}-\mathbf{W}$ has rank $Q-1$ for a connected graph, the ICAR density
is improper; the sum-to-zero constraint in \eqref{eq:icar} ensures
identifiability. The model reduces to the non-spatial simplex GLM when
$\phi_{k[i]} \equiv 0$, and to spatial beta regression when the simplex
density in Equation~\eqref{eq:simplex} is replaced by the beta likelihood of
Section~\ref{subsec:methods}.

Collecting the regression coefficients and the latent field in
$\boldsymbol{\theta}=(\boldsymbol{\beta},\boldsymbol{\gamma},\mathbf{v},
\mathbf{u}^*)$, and conditional on the hyperparameters $\sigma_\phi$ and
$\rho$, the likelihood of the observed outcomes
$\mathbf{y}=(y_1,\ldots,y_N)^\top$ is
\begin{equation}
\begin{aligned}
L(\boldsymbol{\theta},\sigma_\phi,\rho;\mathbf{y})
  &= \prod_{i=1}^{N} f(y_i;\mu_i,\sigma_i^2) \\
  &= \prod_{i=1}^{N}
    \left[2\pi\sigma_i^2 y_i^3(1-y_i)^3\right]^{-1/2}
    \exp\!\left\{-\frac{d(y_i;\mu_i)}{2\sigma_i^2}\right\},
\end{aligned}
\label{eq:likelihood}
\end{equation}
where $\mu_i$ and $\sigma_i^2$ are the functions of $\boldsymbol{\theta}$,
$\sigma_\phi$ and $\rho$ given by Equations~\eqref{eq:submodels} and
\eqref{eq:bym2}.

\subsection{Priors, posterior and estimation}
\label{subsec:priors}

We specify priors for all the unknown parameters as follows:
\begin{equation}
\beta_j \sim N(0,s_\beta^2),\;\;
\gamma_l \sim N(m_\gamma,s_\gamma^2),\;\;
\sigma_\phi \sim \mathrm{Exponential}(\lambda),\;\;
\rho \sim \mathrm{Beta}(0.5,0.5),
\label{eq:priors}
\end{equation}
for $j=1,\ldots,p$ and $l=1,\ldots,q$, together with
$v_k\overset{\mathrm{iid}}{\sim}N(0,1)$ and the ICAR prior
\eqref{eq:icar} for $\mathbf{u}^*$. The values of $s_\beta$, $m_\gamma$ and
$s_\gamma$ differ by model and analysis and are given in
Table~\ref{tab:priors}; the same normal prior is applied to every element of
$\boldsymbol{\gamma}$, intercept and slopes alike. Because $\gamma$ is on the
$\log\sigma^2$ scale for the simplex and the $\log\kappa$ scale for the beta,
the two dispersion priors are not directly comparable. In the simulation, the
simplex prior is centred at $\sigma^2=1$ and the beta prior at $\kappa\approx10$.
In the application, the dispersion priors are centred on the dispersion level
implied by the observed mean and variance of the outcomes
($\log\sigma^2\approx2.0$ for the simplex and $\log\kappa\approx3.9$ for the
beta), and a slightly tighter prior is used for $\boldsymbol{\beta}$. The scale
$s_\beta=2.5$ is adapted from \citet{gelman2008}. The prior on
$\sigma_\phi$ is the penalised complexity (PC) prior of \citet{simpson2017},
which shrinks towards the base model with no spatial variation. It is
calibrated through a tail statement $P(\sigma_\phi>U)=\alpha$, which for an
exponential prior gives $\lambda=-\ln(\alpha)/U$. We take $U=1$ and
$\alpha=0.01$, so $\lambda=-\ln(0.01)=4.61$. On the logit scale, $\sigma_\phi=1$
would mean that, after adjusting for covariates, areas at the 97.5th and
2.5th percentiles of the spatial effect differ in the odds of the outcome by a
factor of about $e^{3.92}\approx50$; treating
residual spatial variation of this size as unlikely, but not excluded, makes
the prior weakly informative. For $\rho$, we use the symmetric prior
$\mathrm{Beta}(0.5,0.5)$, which gives equal prior weight to predominantly
structured and predominantly unstructured spatial variation.

\begin{table}[ht]
\centering
\caption{Prior distributions used for the spatial simplex and spatial beta
models in the simulation study and in the application. $\gamma_l$ is on the
$\log\sigma^2$ scale for the simplex and the $\log\kappa$ scale for the beta;
its prior applies to every element of $\boldsymbol{\gamma}$, intercept and
slopes alike. The PC prior on $\sigma_\phi$ satisfies $P(\sigma_\phi>1)=0.01$.}
\label{tab:priors}
\begin{tabularx}{\linewidth}{@{}l >{\centering\arraybackslash}X >{\centering\arraybackslash}X >{\centering\arraybackslash}X >{\centering\arraybackslash}X@{}}
\toprule
 & \multicolumn{2}{c}{Simulation study} & \multicolumn{2}{c}{Application} \\
\cmidrule(lr){2-3}\cmidrule(l){4-5}
Parameter & Sp.\ simplex & Sp.\ beta & Sp.\ simplex & Sp.\ beta \\
\midrule
$\beta_j$ & $N(0,\,2.5^2)$ & $N(0,\,2.5^2)$ & $N(0,\,2^2)$ & $N(0,\,2^2)$ \\
$\gamma_l$ & $N(0,\,0.5^2)$ & $N(2.3,\,0.3^2)$ & $N(2.0,\,0.5^2)$ & $N(3.9,\,0.5^2)$ \\
$\sigma_\phi$ & \multicolumn{4}{c}{$\mathrm{Exponential}(4.61)$, PC prior \citep{simpson2017}} \\
$\rho$ & \multicolumn{4}{c}{$\mathrm{Beta}(0.5,\,0.5)$} \\
$v_k$ & \multicolumn{4}{c}{$N(0,1)$} \\
$\mathbf{u}^*$ & \multicolumn{4}{c}{ICAR, Equation~\eqref{eq:icar}, scaled \citep{sorbye2014}} \\
\bottomrule
\end{tabularx}
\end{table}

By Bayes' theorem, the joint posterior distribution is proportional to the
likelihood \eqref{eq:likelihood} multiplied by the priors:
\begin{equation}
p(\boldsymbol{\theta},\sigma_\phi,\rho\mid\mathbf{y})
  \propto
  L(\boldsymbol{\theta},\sigma_\phi,\rho;\mathbf{y})
  \prod_{j=1}^{p} p(\beta_j)
  \prod_{l=1}^{q} p(\gamma_l)
  \prod_{k=1}^{Q} p(v_k)\;
  p(\mathbf{u}^*)\;p(\sigma_\phi)\;p(\rho).
\label{eq:posterior}
\end{equation}
The posterior has no closed form and is estimated by Hamiltonian Monte Carlo
using the No-U-Turn Sampler \citep{hoffman2014} in Stan \citep{carpenter2017}
with four chains, and the BYM2 effect is implemented in non-centred form
(Equation~\eqref{eq:bym2}). Simulation fits use 2{,}000 warmup and 2{,}000
sampling iterations per chain, a target acceptance rate of 0.95 and a maximum
tree depth of 12 (0.97 and 15 in the heteroskedastic scenario). The
application fits use 4{,}000 warmup and 4{,}000 sampling iterations per chain,
a target acceptance rate of 0.99 for the simplex and 0.97 for the beta, and a
maximum tree depth of 18.
Convergence is assessed by the rank-normalised potential scale reduction
factor $\hat R$ \citep{vehtari2021}, which compares between-chain and
within-chain variability and approaches 1 when the chains have mixed. A
spatial fit is excluded from primary summaries if more than 10\% of monitored
parameters have $\hat R>1.01$ or if any divergent transition occurs;
effective sample sizes are retained as secondary diagnostics. The exclusion
rate, the percentage of fits in a scenario that fail this rule, is reported
in Section~\ref{subsec:convergence}.

\section{Simulation Design}
\label{sec:simdesign}

The design follows the ADEMP (Aims, Data-generating mechanisms, Estimands, 
Methods, and Performance measures)
framework \citep{morris2019} and answers four
questions. Is interval coverage near nominal when data are generated from the
spatial simplex model itself, and do
error and interval width decrease approximately as $N^{-1/2}$ over the sampled
sizes? How
does it degrade under mild and severe distributional misspecification? What
does ignoring spatial structure cost? And can it recover a covariate-driven
dispersion sub-model, the capability the beta cannot supply on a comparable
scale?

\subsection{Data-generating mechanisms}
\label{subsec:dgms}

Simulations use a circular (ring) lattice of $Q$ units with two neighbours
each and $m$ observations per unit: Small ($Q=30$, $m=8$, $N=240$), Medium
($Q=50$, $m=10$, $N=500$) and Large ($Q=100$, $m=12$, $N=1{,}200$). The
idealised lattice holds node degree constant and isolates distributional
behaviour from graph geometry. Note that $Q$, not $N$, governs the information
available about the spatial hyperparameters.

Covariates were set as $x_{i1}\sim N(0,1)$, $x_{i2}\sim\mathrm{Bernoulli}(0.5)$,
$x_{i3}\sim\mathrm{Uniform}(0,1)$, $x_{i4}\sim N(0,1)$, with
$\boldsymbol{\beta}^*=(0,\,0.5,\,-0.3,\,0.4,\,0.2)^\top$; spatially
uninformative covariates isolate spatial dependence from confounding
\citep{hodges2010}. Two configurations are used, weak ($\sigma_\phi^*=0.30$)
and strong ($\sigma_\phi^*=0.80$), with $\rho^*=0.70$ throughout, and
$\boldsymbol{\phi}$ drawn fresh each replicate from the same scaled BYM2
construction used by both fitted spatial models. With $\mu_i =
\operatorname{logit}^{-1}(\mathbf{x}_i^\top\boldsymbol{\beta}^*+\phi_{k[i]})$,
the DGPs are: \textbf{DGP1}, $Y_i\sim\mathrm{Simplex}(\mu_i,0.80)$ (correct
specification); \textbf{DGP2}, $Y_i\sim\mathrm{Beta}(\mu_i\kappa,(1-\mu_i)\kappa)$
with $\kappa=20$ (mild misspecification, the two families being nearly
exchangeable near $\mu=0.5$); and \textbf{DGP3}, the same with $\kappa=5$
(severe). Three further groups are run: \emph{boundary} scenarios repeating all
three DGPs at $\beta_0=\pm1.5$ ($\bar\mu\approx0.82$ and $0.18$);
a \emph{heteroskedastic} scenario applying DGP1 with $\log(\sigma^2_i)=0.50+
0.40x_{i1}-0.30x_{i2}$; and a \emph{contamination} scenario replacing 5\% of
responses at medium sample size by Uniform$(0,1)$ or by boundary-pushing
Beta$(0.5,0.5)$ draws. The full factorial layout is presented in
Table~S1; it comprises 64 cells and, at 100 replicates
per cell, 6{,}400 replicate datasets.

The design therefore contains misspecification in both directions. DGP2 and
DGP3 generate beta outcomes, which the spatial simplex misspecifies. DGP1 and
its boundary variants generate simplex outcomes, to which the spatial beta is
also fitted, so the reverse case, simplex data analysed with a beta model, is
evaluated on the same replicates.

\subsection{Methods and performance measures}
\label{subsec:methods}

Three models are fitted to every dataset. The \emph{spatial beta} benchmark is
identical in hierarchical structure to the spatial simplex model of
Section~\ref{sec:methodology} (the same linear predictor, BYM2 effect, and
priors on the mean and spatial parameters), differing in the likelihood and in
the prior on its dispersion coefficients (Table~\ref{tab:priors}),
$Y_i \sim \mathrm{Beta}(\mu_i\kappa_i,(1-\mu_i)\kappa_i)$ with
$\log(\kappa_i)=\mathbf{z}_i^\top\boldsymbol{\gamma}$ and variance function
$V(\mu_i)=\mu_i(1-\mu_i)$, so the comparison isolates the distributional
assumption. The \emph{non-spatial simplex GLM} omits $\phi$ entirely,
isolating the cost of ignoring spatial structure.

Estimands are $\boldsymbol{\beta}^*$, $\sigma_\phi^*$, $\rho^*$ and
$\boldsymbol{\phi}$. Metrics are computed per replicate and summarised over
$R=100$ replicates as means with Monte Carlo standard errors (MCSE), giving an
MCSE near 3 percentage points for coverage close to 90\%. We report bias,
root mean squared error (RMSE), median absolute error, 90\% credible-interval
coverage, the continuous ranked probability score
\citep[CRPS;][]{gneiting2007}, latent-field correlation, and expected log
predictive density by Pareto-smoothed importance sampling leave-one-out
cross-validation \citep[ELPD; PSIS-LOO;][]{vehtari2017}. Empirical
sample-size scaling is summarised by the log--log slope, the slope of a
least-squares regression of $\log(\mathrm{RMSE})$ (or $\log$ interval width)
on $\log N$ across the three sample sizes; a slope near $-0.5$ is what
$N^{-1/2}$ scaling implies. Sample-size scaling uses pooled slope RMSE, whereas
Table~\ref{tab:tab:main_performance} reports the mean of replicate-specific
fixed-effect RMSEs. Lower values are better for the
error and score measures; higher values are better for correlation and ELPD.

\section{Simulation Results}
\label{sec:results}

\subsection{Diagnostics}
\label{subsec:convergence}

A fit is excluded from the primary summaries if it fails the convergence rule
of Section~\ref{subsec:priors}: more than 10\% of monitored parameters with
$\hat R>1.01$, or any divergent transition. $\hat R$ is the rank-normalised
potential scale reduction factor, which compares variability between and
within chains and approaches 1 when the chains have mixed. The exclusion rate
is the percentage of fits in a scenario that fail this rule. Spatial-simplex
exclusion rates are 4.5\% under DGP1, 4.5\% under DGP2, and 8.0\% under DGP3;
the corresponding spatial-beta rates are 2.0\%, 1.7\%, and 0.8\%. One primary
fit has divergent transitions; every other exclusion is due to $\hat R$.
Including the excluded fits changes slope coverage by at most 0.015, so the
conclusions about calibration do not depend on the rule. It does raise
spatial-simplex RMSE, by 2--55\% across cells and most at $N=1{,}200$, because
non-converged simplex fits are markedly less accurate; spatial-beta RMSE
changes by at most 2\%. RMSE comparisons in this section therefore refer to
converged fits. Across the additional boundary, heteroskedastic, and
contamination programme, 8{,}779 of 9{,}200 spatial fits (95.4\%) satisfy the
same rule. In the DGP1 boundary scenarios the spatial simplex fails it more
often than the spatial beta (7.0\% against 1.6\% of fits); restricting the
comparison to replicates in which both models converged gives essentially the
results of Table~S4 (beta/simplex RMSE ratio
1.14--1.47).

\subsection{Calibration, recovery, and misspecification}
\label{subsec:consistency}
\label{subsec:dgp1}
\label{subsec:misspec}

\begin{figure}[htbp]
  \centering
  \includegraphics[width=0.78\linewidth]{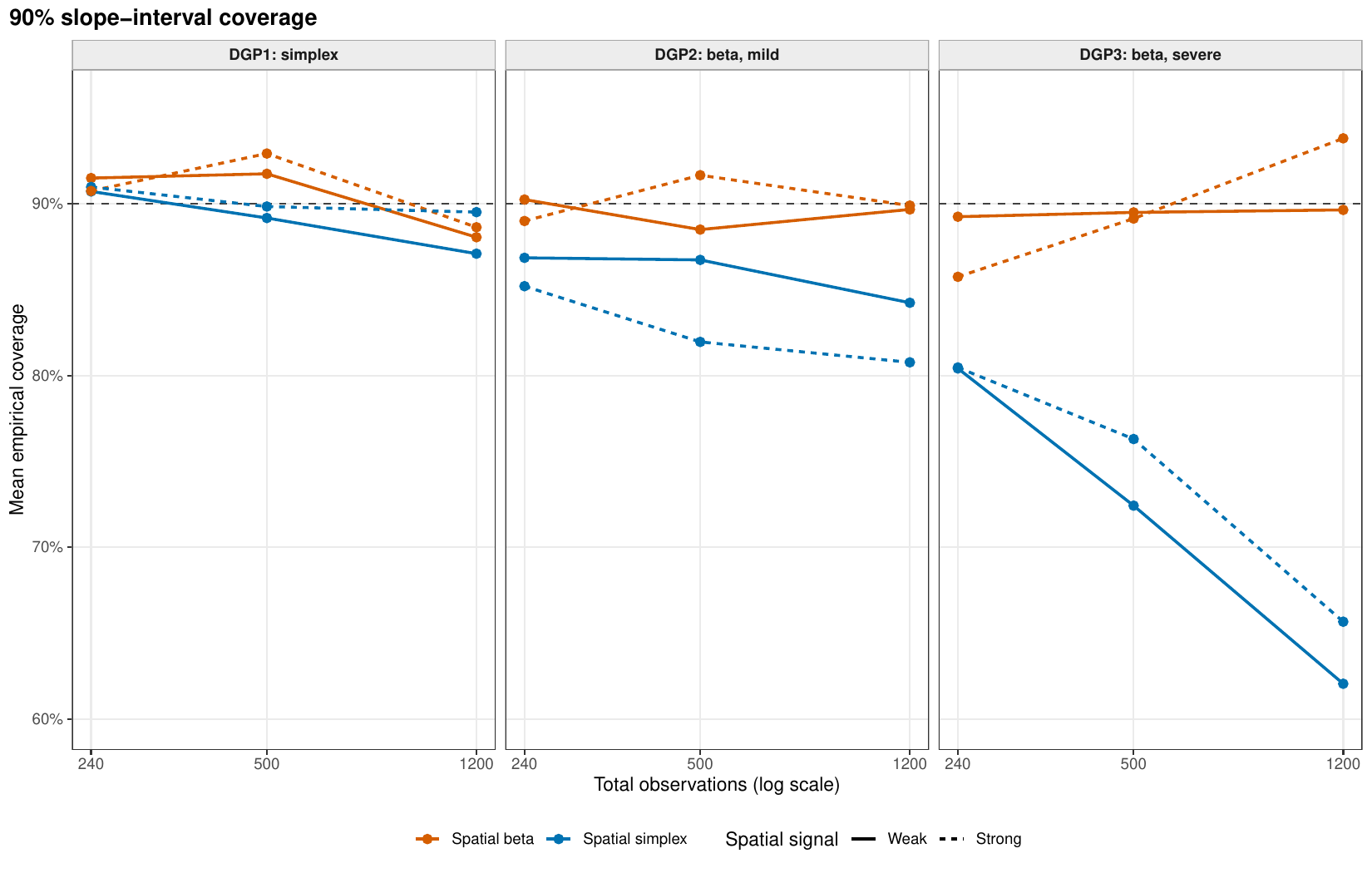}
  \caption{Empirical 90\% credible-interval coverage of fixed-effect slopes
    by data-generating process and sample size.}
  \label{fig:coverage_dgp}
\end{figure}

Under DGP1, spatial-simplex slope RMSE decreases from 0.0546 at $N=240$ to
0.0253 at $N=1{,}200$ under weak spatial signal, and from 0.0533 to 0.0235
over the same range under strong signal. The corresponding log--log slopes
(Section~\ref{subsec:methods}) are $-0.476$ and $-0.508$; interval-width
slopes are $-0.519$ and $-0.526$. Mean slope coverage is 0.896 and ranges from
0.871 to 0.910 across the six cells. Figure~\ref{fig:coverage_dgp} shows
coverage by DGP and sample size, and Table~\ref{tab:tab:main_performance}
reports coverage, RMSE and CRPS for both spatial models under strong spatial
dependence. These results support near-nominal calibration
and approximately inverse-square-root empirical scaling over the range studied,
but three sample sizes do not establish an asymptotic contraction theorem.

\begin{table}[htbp]
\centering
\caption{\label{tab:tab:main_performance}Simulation performance under strong spatial dependence
($\sigma_\phi^* = 0.80$, $\rho^* = 0.70$).}
\centering
\resizebox{\ifdim\width>\linewidth\linewidth\else\width\fi}{!}{
\fontsize{9}{11}\selectfont
\begin{tabular}[t]{lllrrrrrr}
\toprule
DGP & $N$ ($Q\times m$) & Model & Coverage & MCSE(Cov) & RMSE & MCSE(RMSE) & CRPS & MCSE(CRPS)\\
\midrule
DGP1 & 240 ($30\times8$) & Sp. Simplex & 0.861 & 0.035 & 0.065 & 0.003 & 0.049 & 0.001\\
DGP1 & 240 ($30\times8$) & Sp. Beta & 0.882 & 0.032 & 0.068 & 0.003 & 0.050 & 0.001\\
DGP1 & 500 ($50\times10$) & Sp. Simplex & 0.912 & 0.029 & 0.042 & 0.002 & 0.049 & 0.000\\
DGP1 & 500 ($50\times10$) & Sp. Beta & 0.906 & 0.029 & 0.043 & 0.002 & 0.050 & 0.000\\
DGP1 & 1{,}200 ($100\times12$) & Sp. Simplex & 0.899 & 0.030 & 0.029 & 0.001 & 0.049 & 0.000\\
DGP1 & 1{,}200 ($100\times12$) & Sp. Beta & 0.874 & 0.033 & 0.032 & 0.001 & 0.049 & 0.000\\
DGP2 & 240 ($30\times8$) & Sp. Simplex & 0.836 & 0.037 & 0.104 & 0.006 & 0.066 & 0.001\\
DGP2 & 240 ($30\times8$) & Sp. Beta & 0.888 & 0.032 & 0.080 & 0.004 & 0.061 & 0.001\\
DGP2 & 500 ($50\times10$) & Sp. Simplex & 0.863 & 0.035 & 0.068 & 0.004 & 0.065 & 0.001\\
DGP2 & 500 ($50\times10$) & Sp. Beta & 0.894 & 0.031 & 0.052 & 0.002 & 0.060 & 0.000\\
DGP2 & 1{,}200 ($100\times12$) & Sp. Simplex & 0.854 & 0.036 & 0.045 & 0.002 & 0.064 & 0.001\\
DGP2 & 1{,}200 ($100\times12$) & Sp. Beta & 0.916 & 0.028 & 0.033 & 0.002 & 0.058 & 0.000\\
DGP3 & 240 ($30\times8$) & Sp. Simplex & 0.853 & 0.037 & 0.295 & 0.020 & 0.138 & 0.002\\
DGP3 & 240 ($30\times8$) & Sp. Beta & 0.868 & 0.034 & 0.135 & 0.006 & 0.111 & 0.001\\
DGP3 & 500 ($50\times10$) & Sp. Simplex & 0.781 & 0.042 & 0.279 & 0.016 & 0.141 & 0.002\\
DGP3 & 500 ($50\times10$) & Sp. Beta & 0.904 & 0.029 & 0.092 & 0.004 & 0.110 & 0.001\\
DGP3 & 1{,}200 ($100\times12$) & Sp. Simplex & 0.693 & 0.049 & 0.251 & 0.015 & 0.140 & 0.001\\
DGP3 & 1{,}200 ($100\times12$) & Sp. Beta & 0.908 & 0.029 & 0.053 & 0.002 & 0.108 & 0.001\\
\bottomrule
\end{tabular}}
\par\smallskip
\begin{minipage}{\linewidth}\footnotesize
\textit{Note.} DGP1 is correctly specified simplex data; DGP2 and DGP3 are
mild and severe beta misspecification, respectively. MCSE = Monte Carlo
standard error. $N$ is the number of observations,
$Q$ the number of areal units and $m$ the observations per unit. Results use fits meeting the prespecified convergence criteria.
\end{minipage}
\end{table}

Under DGP1, mean spatial-simplex estimates of $\sigma_\phi$ are 0.293--0.311
when the truth is 0.30 and 0.750--0.778 when the truth is 0.80. The
correlation between true and estimated spatial effects, averaged across
replicates within each cell, ranges from 0.881 to 0.987 across the six DGP1
cells (Table~S3). In the strong configuration, the
spatial-scale prior assigns only $P(\sigma_\phi>0.80)\approx0.025$; this
provides context for the modest downward shift in the estimated scale. The
same prior is used for both spatial models, so it does not confound their
distributional comparison. Recovery of the mixing parameter is
weaker: mean estimates are 0.553--0.658 when $\rho^*=0.70$, with RMSE
0.133--0.255. Because information about these hyperparameters scales with the
number of areas $Q$, and the PC prior shrinks toward no spatial variation,
$\rho$ is used descriptively and does not support a strong mechanistic claim.

The beta-generated scenarios isolate distributional misspecification because
their spatial generator matches the fitted BYM2 construction. Under DGP2, the
spatial simplex has modest undercoverage under strong signal (0.836--0.854)
versus 0.888--0.916 for the beta. Under DGP3, simplex coverage falls to 0.693
at large $N$ under strong signal and its RMSE is three to five times that of
the beta. The spatial beta maintains coverage of 0.868--0.908. This pattern is
consistent with concentration around a pseudo-true value under misspecification
\citep{white1982,kleijn2012}, but the simulation is not a theorem-level test.
Ignoring spatial structure is costly: under strong signal, the non-spatial
simplex has fixed-effect RMSE about 1.7--2.1 times that of the spatial models
and mean squared prediction residual roughly four times larger.

The reverse misspecification, simplex outcomes fitted with the spatial beta,
is mild near $\bar\mu\approx0.5$: under DGP1 the spatial beta has slope
coverage 0.881--0.929 and slope RMSE within 6\% of the spatial simplex, as
expected where the two families are nearly exchangeable. It becomes
consequential near the boundaries. In the DGP1 boundary scenarios the spatial
simplex has slope coverage 0.888--0.927, whereas the spatial beta has
0.794--0.895 and slope RMSE 15--45\% higher than the simplex in every cell
(Table~S4; Figure~S5).
Misspecification therefore has costs in both directions, and their size
depends on where the mean lies.

Boundary scenarios sharpen the comparison in the other direction as well.
Under DGP2, the spatial beta performs better.
Under DGP3 with weak signal, simplex coverage falls to 0.608--0.637 at large
$N$. Under strong signal it can appear near nominal, but only with RMSE
0.246--0.589 and mean 90\% interval width 0.947--1.752, so coverage alone is
misleading. Full boundary results are given in Figures~S5--S7.

\subsection{Sensitivity analyses}
\label{subsec:sensitivity}

With covariate-dependent simplex dispersion, spatial-simplex slope coverage is
0.886--0.908 and dispersion-coefficient coverage is 0.883--0.913. The models'
mean CRPS differs by at most 0.004, so the advantage is direct interpretation
of simplex dispersion rather than a large predictive gain. The beta precision
and simplex dispersion coefficients are not comparable because their mapping
depends on $\mu$.

Gross-error contamination is a clear limitation. With 5\% random contamination,
spatial-simplex slope coverage is 0.574--0.629 versus 0.703--0.717 for the
beta; with boundary-pushing contamination it falls to 0.503--0.511 versus
0.690--0.700. Boundary-contamination RMSE is 0.354--0.390 for the simplex and
0.087--0.092 for the beta. This concerns observations drawn outside the
assumed family, not influence under a correctly specified simplex model
\citep{espinheira2019,huber1964}.

\section{Application: Under-5 Mortality Across Africa}
\label{sec:application}

\subsection{Data and distributional suitability}
\label{subsec:appdata}

We apply the model to under-5 mortality rate (U5MR) data for 54 African
countries in 2022 \citep{worldbank2022}, expressed as a proportion of live
births. The data are strongly concentrated near the lower boundary: 91\% of
countries fall below 0.10, with mean $\bar y=0.058$ and variance
$s^2=0.00116$ (Figure~S11; the observed map is panel~(a) of Figure~\ref{fig:africa_maps}).

\begin{figure}[htbp]
  \centering
  \includegraphics[width=\linewidth]{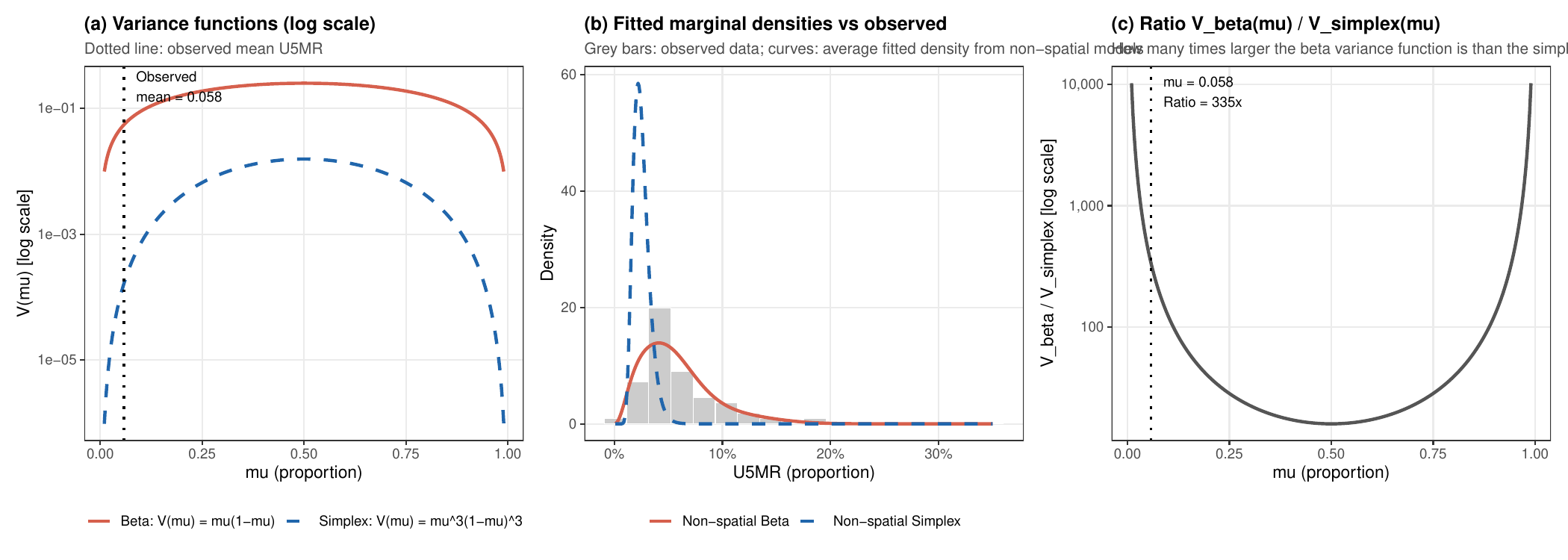}
  \caption{Variance-function diagnostic for the Africa under-5 mortality
    application.}
  \label{fig:vf_diag}
\end{figure}

The variance-function diagnostic reported later in this section
(Figure~\ref{fig:vf_diag}) favours the beta as the marginal family for these
data. The application therefore serves as a stress test of the
spatial simplex model, rather than a demonstration of its superiority.

Five covariates enter the mean sub-model: log GDP per capita, log health
expenditure per capita, percentage urban population, total fertility rate and
female education, standardised before fitting. The application uses the
prespecified homoskedastic dispersion sub-model ($\mathbf{z}_i=1$): with 54
observations and five mean covariates, a covariate-dependent dispersion
sub-model would be weakly identified, so that capability is assessed in the
heteroskedastic simulation scenario of Section~\ref{subsec:sensitivity}
instead. Adjacency is defined by shared land
borders, with the ICAR precision scaled following \citet{sorbye2014}. Six
island states, including Madagascar, share no land border with any country;
because an ICAR component is improper on a disconnected graph and isolated
nodes receive no structured smoothing, they are linked to regional maritime
neighbours (Table~S7). The resulting connected
graph is used for both spatial models.

The variance functions diverge sharply here. At $\bar y=0.058$ the beta's
$\mu(1-\mu)$ evaluates to $0.0546$ against the simplex's $\mu^3(1-\mu)^3 =
1.63\times10^{-4}$, a factor of 335; the ratio $1/[\mu^2(1-\mu)^2]$ has minimum
16 at $\mu=0.5$ and grows toward the boundaries (Figure~\ref{fig:vf_diag}).
Matching $s^2$ therefore requires a modest $\hat\kappa\approx46$ for the beta
but $\hat\sigma^2\approx7.1$ for the simplex, at which the simplex at
$\mu=0.50$ has standard deviation $\approx0.33$ and readily generates
replications beyond the observed maximum of 0.18. Intercept-only fits give
AIC $=-221.6$ (beta) and $-218.0$ (simplex); at $\Delta$AIC $=3.6$, below the
conventional threshold of 4--5 \citep{burnham2004}, the two should be regarded
as competing rather than separated. Both pass a Kolmogorov--Smirnov test
($D=0.084$ and $0.132$ against a critical value of $0.185$), but with $N=54$
the test has little power against the alternatives at issue, since the fitted
CDFs differ most in a tail containing few observations. The discriminating
evidence is variance reproduction: the variance implied by the fitted beta
differs from $s^2$ by 3.1\%, whereas the simplex overestimates it by 39.7\%.

This clarifies a point easily misread in the literature. The simplex's cited
advantage concerns the \emph{shape} of its density near the boundaries. Its
\emph{variance function}, however, is smaller than the beta's for every
$\mu\in(0,1)$, so, at a very small mean, an inflated $\sigma^2$ is needed to
match the observed spread, which then overdisperses the predictive
distribution at intermediate $\mu$. Shape advantage and variance-function
magnitude are distinct properties, and only the first recommends the simplex
near the boundaries.

\subsection{Results}
\label{subsec:appresults}

Both Bayesian models converged cleanly (maximum $\hat R<1.01$, no divergent
transitions, all effective sample sizes above 400;
Table~S9). Table~\ref{tab:tab:africa_model_comparison}
summarises predictive performance. ELPD-LOO is
135.71 (SE 5.35) for the spatial beta and 133.34 (SE 6.77) for the spatial
simplex; the paired difference is 2.37 (SE 3.38), so predictive accuracy is not
meaningfully separated. CRPS is essentially identical (0.00955 and 0.00958),
while RMSE is 0.0174 and 0.0198. Both non-spatial models are worse on RMSE,
confirming a measurable spatial component. The simplex has
$p_\text{LOO}=18.2$ against the beta's 9.6.

\begin{table}[!h]
\centering
\caption{\label{tab:tab:africa_model_comparison}Predictive and fit comparisons for the Africa
under-5 mortality application.}
\centering
\resizebox{\ifdim\width>\linewidth\linewidth\else\width\fi}{!}{
\fontsize{9}{11}\selectfont
\begin{tabular}[t]{lrrrrrrl}
\toprule
Model & RMSE & ELPD-LOO & SE & p-LOO & $\Delta$ELPD & $\Delta$SE & CRPS\\
\midrule
Spatial Beta (BYM2)    & 0.0174 & 135.7 & 5.4 & 9.6  & 0.00 (ref.) & 0.00 & 0.0095 \\
Spatial Simplex (BYM2) & 0.0198 & 133.3 & 6.8 & 18.2 & $-$2.37     & 3.38 & 0.0096 \\
Non-spatial Beta       & 0.0194 & ---   & --- & ---  & ---         & ---  & ---    \\
Non-spatial Simplex    & 0.0239 & ---   & --- & ---  & ---         & ---  & ---    \\
\bottomrule
\end{tabular}}
\par\smallskip
\begin{minipage}{\linewidth}\footnotesize
\textit{Note.} Higher ELPD-LOO indicates better expected out-of-sample
predictive performance; $\Delta$ELPD is relative to Spatial Beta. p-LOO is the
effective number of parameters. Lower RMSE and CRPS are better. Dashes indicate
metrics unavailable for the frequentist non-spatial fits.
\end{minipage}
\end{table}

Both models agree on the direction and approximate magnitude of all covariate
effects (Table~\ref{tab:tab:africa_coefficients}). Fertility rate is the
strongest and most precisely estimated positive predictor, with posterior mean
0.422 (95\% CI $[0.170,0.660]$) under the simplex and 0.319 ($[0.138,0.505]$)
under the beta. Female education is negative in both and credible at the 95\%
level under the beta ($-0.154$, $[-0.298,-0.004]$), marginally spanning zero
under the simplex. GDP, health expenditure and urbanisation are uncertain in
both. The simplex produces consistently wider intervals, reflecting the lower
inferential efficiency under mild boundary misspecification identified in the
simulation. The spatial patterns are broadly consistent between models. The
marginal spatial-scale means are 0.228 and 0.107. The mixing
parameter is weakly identified: its means are 0.664 and 0.546, but both 95\%
intervals span almost the whole unit interval. It therefore cannot support a
strong claim about the structured fraction of residual variation
(Figures~S12 and S13,
Table~S8). Posterior predictive
checks show the beta enveloping the observed density closely while the simplex
generates heavier right tails exceeding the observed maximum, exactly as the
variance function diagnostic predicts.

\begin{figure}[htbp]
  \centering
  \includegraphics[width=\linewidth]{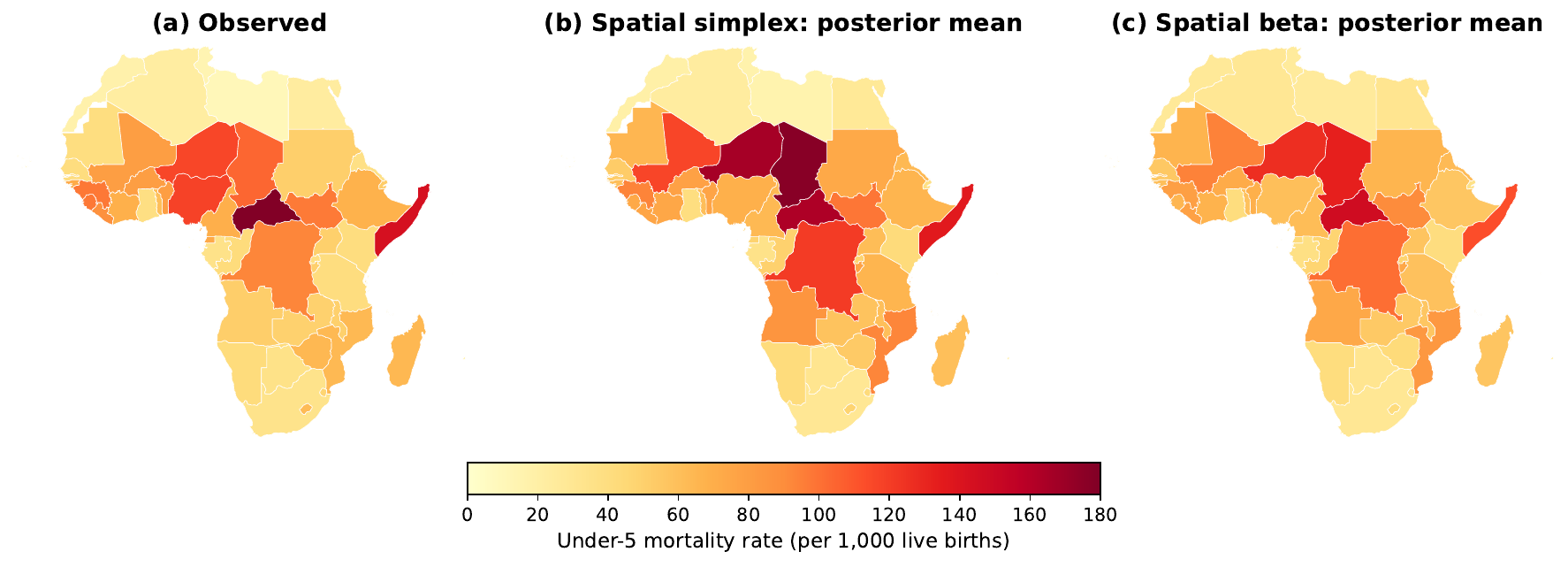}
  \caption{Observed and model-based under-5 mortality rates across 54 African
    countries, 2022, per 1,000 live births: (a) observed World Bank
    estimates; (b) posterior mean from the spatial simplex model; (c)
    posterior mean from the spatial beta model. All panels share one colour
    scale.}
  \label{fig:africa_maps}
\end{figure}

Figure~\ref{fig:africa_maps} places the posterior mean under-5 mortality rate
from each spatial model beside the observed rates. Both models reproduce the
main geographical pattern: low mortality across North Africa and the southern
cone, and a high-mortality belt across the Sahel and Central Africa. Both also
smooth the extremes, but differently. The spatial simplex departs further
from the observed values in the Sahel, raising Chad from an observed 104 to
177 per 1,000 and Niger from 116 to 166, where the spatial beta gives 132 and
126. Both models substantially underpredict Nigeria (observed 118; fitted 69
and 60). The
spatial beta tracks the observed values more closely overall, consistent with
its lower RMSE in Table~\ref{tab:tab:africa_model_comparison}.

\begin{table}[!h]
\centering
\caption{\label{tab:tab:africa_coefficients}Fixed-effect posterior summaries for the Africa
under-5 mortality application.}
\centering
\resizebox{\ifdim\width>\linewidth\linewidth\else\width\fi}{!}{
\fontsize{9}{11}\selectfont
\begin{tabular}[t]{lll}
\toprule
Covariate & Sp. Simplex & Sp. Beta\\
\midrule
Log GDP pc & -0.031 (0.163) [-0.351, 0.292] & -0.165 (0.132) [-0.422, 0.097]\\
Log health exp. pc & 0.024 (0.165) [-0.302, 0.349] & 0.106 (0.138) [-0.168, 0.373]\\
Urbanisation & -0.105 (0.090) [-0.283, 0.072] & -0.015 (0.076) [-0.161, 0.135]\\
Fertility & 0.422 (0.124) [0.170, 0.660]** & 0.319 (0.094) [0.138, 0.505]**\\
Female education & -0.181 (0.111) [-0.405, 0.033] & -0.154 (0.075) [-0.298, -0.004]**\\
\bottomrule
\end{tabular}}
\par\smallskip
\begin{minipage}{\linewidth}\footnotesize
\textit{Note.} Entries are posterior mean (standard deviation) [95\% credible
interval] on the logit scale. ** and * denote 95\% and 90\% credible intervals,
respectively, that exclude zero.
\end{minipage}
\end{table}

\section{Discussion}
\label{sec:discussion}

Spatial simplex regression is a specialised, rather than default, alternative
to spatial beta regression. When diagnostics support a simplex-compatible
mean--variance relationship and covariate-dependent simplex dispersion is
scientifically important, it provides calibrated fixed-effect inference under
correct specification while accounting for areal dependence. Its distinctive
contribution is direct inference on covariate-dependent simplex dispersion.

Observations near zero or one alone do not justify selecting the simplex,
nor do they justify defaulting to the beta: when boundary outcomes are
genuinely simplex-generated, the spatial beta undercovers and is less
efficient.
Under beta-like outcomes, calibration deteriorates; under severe
misspecification or gross-error contamination, the spatial beta is more
reliable. Boundary scenarios further show that nominal-looking coverage can
reflect excessively wide intervals, so coverage must be interpreted alongside
RMSE and interval width. Distributional diagnostics therefore become more,
not less, important as sample size increases.

Fits failing the convergence criteria were more common for the spatial simplex
than for the spatial beta, although an analysis including all fits preserved the main
conclusions. The mixing parameter $\rho$ was weakly identified in both the
simulations and the Africa application and should not support strong
mechanistic claims. In contrast, the marginal spatial scale and latent field
were recovered more reliably under correct specification.

In the Africa application, the variance-function diagnostic favoured the
beta, and its RMSE was slightly lower; paired ELPD and CRPS did not
meaningfully separate the two spatial models. Both models gave the same
substantive interpretation: fertility was the strongest positive predictor and
female education was protective \citep{Liyewetal2025,Avelinoetal2025}. The
application demonstrates that the spatial simplex model can be fitted to an
irregular graph, but supplies no evidence of an advantage over the spatial
beta.

Two limitations delimit the evidence. The primary simulation uses a ring
lattice, and performance under broader graph topologies remains to be studied.
In addition, spatial hyperparameters are principally informed by the number of
areas ($Q\in\{30,50,100\}$), rather than by the larger observation count, and
their estimation is sensitive to the spatial-scale prior. Natural extensions
include spatio-temporal, zero/one-inflated, robust-mixture, and
approximate-inference formulations.

\section*{CRediT authorship contribution statement}

\textbf{Olamide Akeboi:} Conceptualization, Methodology, Software, Formal
analysis, Investigation, Data curation, Visualization, Funding acquisition,
Writing -- original draft. \textbf{Osafu Augustine Egbon:} Methodology, Validation, Writing --
review \& editing. \textbf{Ezra Gayawan:} Conceptualization, Methodology,
Supervision, Writing -- review and editing.

\section*{Declaration of competing interest}

The authors declare that they have no known competing financial interests or
personal relationships that could have appeared to influence the work reported
in this paper.

\section*{Funding}

Funding: This work was supported by the Petroleum Technology Development Fund
(PTDF), Nigeria [grant number PTDF\slash ED\slash ISS\slash PHD\slash OSA\slash 0108\slash 26], through a PTDF In-Country Scholarship Scheme doctoral award to
O.A. The funder had no role in the study design; in the collection, analysis
and interpretation of data; in the writing of the report; or in the decision to
submit the article for publication.

\section*{Acknowledgements}

This work forms part of the doctoral research of O.A.\ at the Federal
University of Technology, Akure. O.A.\ gratefully acknowledges the Petroleum
Technology Development Fund (PTDF), Nigeria, for the In-Country Scholarship
that supported her doctoral studies. The authors are grateful to colleagues at the
Department of Statistics and the African Institute of Modelling and Analytics
for constructive discussions, and thank Corona Management Systems for providing
access to Deceema, its high-performance computing platform, on which all
simulation replicates and the real-data application were computed.

\section*{Data availability}

The under-5 mortality and covariate data analysed in this study are publicly
available from the World Bank World Development Indicators. All simulated data
can be regenerated from the analysis code. The complete Stan model code,
simulation scripts and analysis pipeline will be made publicly available at
\url{https://github.com/Olamide-seyi/spatial-simplex-phd} upon publication.

\section*{Declaration of generative AI and AI-assisted technologies in the
manuscript preparation process}

During the preparation of this work the authors used
Codex (OpenAI) in
order to assist with restructuring and condensing the text, and preparing
summary tables and figures from results generated by the authors' own analysis
code. After using this tool, the authors reviewed and edited the content as 
needed and take full responsibility for the content of the published article.

\bibliographystyle{elsarticle-harv}
\bibliography{simulation_paper}

@article{kieschnick2003,
  author    = {Kieschnick, Robert and McCullough, B. D.},
  title     = {Regression analysis of variates observed on $(0,1)$:
               percentages, proportions and fractions},
  journal   = {Statistical Modelling},
  year      = {2003},
  volume    = {3},
  number    = {3},
  pages     = {193--213},
  doi       = {10.1191/1471082X03st053oa}
}

@article{ferrari2004,
  author    = {Ferrari, Silvia L. P. and Cribari-Neto, Francisco},
  title     = {Beta regression for modelling rates and proportions},
  journal   = {Journal of Applied Statistics},
  year      = {2004},
  volume    = {31},
  number    = {7},
  pages     = {799--815},
  doi       = {10.1080/0266476042000214501}
}

@article{simas2010,
  author    = {Simas, Alexandre B. and Barreto-Souza, Wagner and Rocha, Andr{\'e}a V.},
  title     = {Improved estimators for a general class of beta regression models},
  journal   = {Computational Statistics \& Data Analysis},
  year      = {2010},
  volume    = {54},
  number    = {2},
  pages     = {348--366},
  doi       = {10.1016/j.csda.2009.08.017}
}

@article{barndorff1991,
  author    = {Barndorff-Nielsen, Ole E. and J{\o}rgensen, Bent},
  title     = {Some parametric models on the simplex},
  journal   = {Journal of Multivariate Analysis},
  year      = {1991},
  volume    = {39},
  number    = {1},
  pages     = {106--116},
  doi       = {10.1016/0047-259X(91)90008-P}
}

@article{song2000,
  author    = {Song, Peter Xue-Kun and Tan, Ming},
  title     = {Marginal models for longitudinal continuous proportional data},
  journal   = {Biometrics},
  year      = {2000},
  volume    = {56},
  number    = {2},
  pages     = {496--502},
  doi       = {10.1111/j.0006-341X.2000.00496.x}
}

@article{song2004,
  author    = {Song, Peter X.-K. and Qiu, Zhenguo and Tan, Ming},
  title     = {Modelling heterogeneous dispersion in marginal models for
               longitudinal proportional data},
  journal   = {Biometrical Journal},
  year      = {2004},
  volume    = {46},
  number    = {5},
  pages     = {540--553},
  doi       = {10.1002/bimj.200110052}
}

@article{qiu2008,
  author    = {Qiu, Zhenguo and Song, Peter X.-K. and Tan, Ming},
  title     = {Simplex mixed-effects models for longitudinal proportional data},
  journal   = {Scandinavian Journal of Statistics},
  year      = {2008},
  volume    = {35},
  number    = {4},
  pages     = {577--596},
  doi       = {10.1111/j.1467-9469.2008.00603.x}
}

@article{espinheira2018,
  author    = {Espinheira, Patr{\'i}cia L. and Silva, Alisson de Oliveira},
  title     = {Nonlinear simplex regression models},
  journal   = {arXiv preprint arXiv:1805.10843},
  year      = {2018},
  url       = {https://arxiv.org/abs/1805.10843}
}

@article{besag1974,
  author    = {Besag, Julian},
  title     = {Spatial interaction and the statistical analysis of lattice systems},
  journal   = {Journal of the Royal Statistical Society: Series B (Methodological)},
  year      = {1974},
  volume    = {36},
  number    = {2},
  pages     = {192--236},
  doi       = {10.1111/j.2517-6161.1974.tb00999.x}
}

@article{besag1991,
  author    = {Besag, Julian and York, Jeremy and Molli{\'e}, Annie},
  title     = {Bayesian image restoration, with two applications in spatial statistics},
  journal   = {Annals of the Institute of Statistical Mathematics},
  year      = {1991},
  volume    = {43},
  number    = {1},
  pages     = {1--20},
  doi       = {10.1007/BF00116466}
}

@article{riebler2016,
  author    = {Riebler, Andrea and S{\o}rbye, Sigrunn H. and Simpson, Daniel
               and Rue, H{\aa}vard},
  title     = {An intuitive {Bayesian} spatial model for disease mapping that
               accounts for scaling},
  journal   = {Statistical Methods in Medical Research},
  year      = {2016},
  volume    = {25},
  number    = {4},
  pages     = {1145--1165},
  doi       = {10.1177/0962280216660421}
}

@article{sorbye2014,
  author    = {S{\o}rbye, Sigrunn H. and Rue, H{\aa}vard},
  title     = {Scaling intrinsic {Gaussian Markov} random field priors in spatial
               modelling},
  journal   = {Spatial Statistics},
  year      = {2014},
  volume    = {8},
  pages     = {39--51},
  doi       = {10.1016/j.spasta.2013.06.004}
}

@article{kalhori2018,
  title={Bayesian inference for spatial beta generalized linear mixed models},
  author={Kalhori Nadrabadi, L and Mohhamadzadeh, M},
  journal={Journal of Sciences, Islamic Republic of Iran},
  volume={29},
  number={2},
  pages={173--185},
  year={2018},
  publisher={University of Tehran}
}

@article{paradinas2016,
  title={Modelling spatially sampled proportion processes},
  author={Paradinas, Iosu and Pennino, Maria Grazia and L{\'o}pez-Qu{\'\i}lez, Antonio and Conesa, David},
  journal={arXiv preprint arXiv:1603.00224},
  year={2016}
}

@article{simpson2017,
  author    = {Simpson, Daniel and Rue, H{\aa}vard and Riebler, Andrea and
               Martins, Thiago G. and S{\o}rbye, Sigrunn H.},
  title     = {Penalising model component complexity: {A} principled, practical
               approach to constructing priors},
  journal   = {Statistical Science},
  year      = {2017},
  volume    = {32},
  number    = {1},
  pages     = {1--28},
  doi       = {10.1214/16-STS576}
}

@article{hoffman2014,
  author    = {Hoffman, Matthew D. and Gelman, Andrew},
  title     = {The {No-U-Turn} sampler: {Adaptively} setting path lengths in
               {Hamiltonian Monte Carlo}},
  journal   = {Journal of Machine Learning Research},
  year      = {2014},
  volume    = {15},
  number    = {1},
  pages     = {1593--1623},
  url       = {http://jmlr.org/papers/v15/hoffman14a.html}
}

@article{carpenter2017,
  author    = {Carpenter, Bob and Gelman, Andrew and Hoffman, Matthew D. and
               Lee, Daniel and Goodrich, Ben and Betancourt, Michael and
               Brubaker, Marcus and Guo, Jiqiang and Li, Peter and Riddell, Allen},
  title     = {Stan: {A} probabilistic programming language},
  journal   = {Journal of Statistical Software},
  year      = {2017},
  volume    = {76},
  number    = {1},
  pages     = {1--32},
  doi       = {10.18637/jss.v076.i01}
}

@article{vehtari2017,
  author    = {Vehtari, Aki and Gelman, Andrew and Gabry, Jonah},
  title     = {Practical {Bayesian} model evaluation using leave-one-out
               cross-validation and {WAIC}},
  journal   = {Statistics and Computing},
  year      = {2017},
  volume    = {27},
  number    = {5},
  pages     = {1413--1432},
  doi       = {10.1007/s11222-016-9696-4}
}

@book{rue2005,
  author    = {Rue, H{\aa}vard and Held, Leonhard},
  title     = {Gaussian {Markov} Random Fields: {Theory} and Applications},
  year      = {2005},
  publisher = {Chapman \& Hall/CRC},
  address   = {Boca Raton, FL},
  series    = {Monographs on Statistics and Applied Probability},
  volume    = {104},
  doi       = {10.1201/9780203492024}
}

@article{vehtari2021,
  author  = {Vehtari, Aki and Gelman, Andrew and Simpson, Daniel and
             Carpenter, Bob and B{\"u}rkner, Paul-Christian},
  title   = {Rank-normalization, folding, and localization: {An} improved
             $\hat{R}$ for assessing convergence of {MCMC}},
  journal = {Bayesian Analysis},
  year    = {2021},
  volume  = {16},
  number  = {2},
  pages   = {667--718},
  doi     = {10.1214/20-BA1221}
}

@article{gelman2008,
  author  = {Gelman, Andrew and Jakulin, Aleks and Pittau, Maria Grazia
             and Su, Yu-Sung},
  title   = {A weakly informative default prior distribution for logistic
             and other regression models},
  journal = {The Annals of Applied Statistics},
  year    = {2008},
  volume  = {2},
  number  = {4},
  pages   = {1360--1383},
  doi     = {10.1214/08-AOAS191}
}

@article{morris2019,
  author  = {Morris, Tim P. and White, Ian R. and Crowther, Michael J.},
  title   = {Using simulation studies to evaluate statistical methods},
  journal = {Statistics in Medicine},
  year    = {2019},
  volume  = {38},
  number  = {11},
  pages   = {2074--2102},
  doi     = {10.1002/sim.8086}
}

@article{gneiting2007,
  author  = {Gneiting, Tilmann and Raftery, Adrian E.},
  title   = {Strictly proper scoring rules, prediction, and estimation},
  journal = {Journal of the American Statistical Association},
  year    = {2007},
  volume  = {102},
  number  = {477},
  pages   = {359--378},
  doi     = {10.1198/016214506000001437}
}

@book{banerjee2014,
  author    = {Banerjee, Sudipto and Carlin, Bradley P. and Gelfand, Alan E.},
  title     = {Hierarchical Modeling and Analysis for Spatial Data},
  edition   = {2nd},
  year      = {2014},
  publisher = {Chapman \& Hall/CRC},
  address   = {Boca Raton, FL},
  doi       = {10.1201/b17115}
}

@article{hodges2010,
  author  = {Hodges, James S. and Reich, Brian J.},
  title   = {Adding spatially-correlated errors can mess up the fixed effect
             you love},
  journal = {The American Statistician},
  year    = {2010},
  volume  = {64},
  number  = {4},
  pages   = {325--334},
  doi     = {10.1198/tast.2010.10052}
}

@article{espinheira2019,
  title={Residual and influence analysis to a general class of simplex regression},
  author={Espinheira, Patr{\'i}cia L. and Silva, Alisson de Oliveira},
  journal={TEST},
  year={2019},
  doi={10.1007/s11749-019-00665-3},
  publisher={Sociedad de Estad{\'i}stica e Investigaci{\'o}n Operativa}
}

@misc{worldbank2022,
  author    = {{World Bank}},
  title     = {Mortality rate, under-5 (per 1,000 live births)},
  howpublished = {World Development Indicators, indicator SH.DYN.MORT},
  year      = {2022},
  url       = {https://data.worldbank.org/indicator/SH.DYN.MORT}
}

@article{Liyewetal2025,
  author  = {Liyew, Bikis and Tesfa, Kemal and Altaye, Kassaye Demeke and Gelaw, Abeje Diress and Bicha, Alemu Teshale and Mamo, Ayanaw Guade and Adane, Kassaw Chekole},
  title   = {Parametric modeling of under-5 children survival among 30 African countries: Lognormal accelerated failure time gamma shared frailty model},
  journal = {PLOS ONE},
  year    = {2025},
  volume  = {20},
  pages   = {e0314955},
  doi     = {10.1371/journal.pone.0314955}
}

@article{Avelinoetal2025,
  author  = {Avelino, Israel C. and Van-D{\'u}nem, Joaquim and Varandas, Lu{\'\i}s},
  title   = {Under-five mortality and social determinants in Africa: a systematic review},
  journal = {European Journal of Pediatrics},
  year    = {2025},
  volume  = {184},
  doi     = {10.1007/s00431-024-05966-w}
}

@article{white1982,
  author  = {White, Halbert},
  title   = {Maximum Likelihood Estimation of Misspecified Models},
  journal = {Econometrica},
  year    = {1982},
  volume  = {50},
  number  = {1},
  pages   = {1--25},
  doi     = {10.2307/1912526}
}

@article{kleijn2012,
  author  = {Kleijn, B. J. K. and van der Vaart, A. W.},
  title   = {The {Bernstein-Von-Mises} theorem under misspecification},
  journal = {Electronic Journal of Statistics},
  year    = {2012},
  volume  = {6},
  pages   = {354--381},
  doi     = {10.1214/12-EJS675}
}

@article{huber1964,
  author  = {Huber, Peter J.},
  title   = {Robust Estimation of a Location Parameter},
  journal = {The Annals of Mathematical Statistics},
  year    = {1964},
  volume  = {35},
  number  = {1},
  pages   = {73--101},
  doi     = {10.1214/aoms/1177703732}
}

@article{burnham2004,
  author  = {Burnham, Kenneth P. and Anderson, David R.},
  title   = {Multimodel Inference: Understanding {AIC} and {BIC} in Model Selection},
  journal = {Sociological Methods \& Research},
  year    = {2004},
  volume  = {33},
  number  = {2},
  pages   = {261--304},
  doi     = {10.1177/0049124104268644}
}

\end{document}